\documentclass[conference,a4paper]{IEEEtran}
\IEEEoverridecommandlockouts
\usepackage{cite}
\usepackage{amsmath,amssymb}
\usepackage{graphicx}
\usepackage{booktabs}
\usepackage{array}
\usepackage[hyphens]{url}
\usepackage{fancyvrb}
\usepackage{algorithm}
\usepackage{algpseudocode}

\begin{document}

\title{VeriMig: A Verification-Gated LLM Framework for\\Sybase ASE to SQL Server Migration}

\author{\IEEEauthorblockN{Prasad Manda}
\IEEEauthorblockA{Independent Researcher\\
United States\\
prasadmanda.tech@gmail.com}
\and
\IEEEauthorblockN{Sharath Chandra Kampili}
\IEEEauthorblockA{Independent Researcher\\
United States\\
sharathchandra.kampili@ieee.org}
\and
\IEEEauthorblockN{Pramod Begur Nagaraj}
\IEEEauthorblockA{Independent Researcher\\
United States\\
pramodbn27@gmail.com}}

\maketitle

\begingroup
\renewcommand\thefootnote{}
\footnotetext{\copyright~2026 IEEE. Personal use of this material is permitted. Permission from IEEE must be obtained for all other uses, in any current or future media, including reprinting/republishing this material for advertising or promotional purposes, creating new collective works, for resale or redistribution to servers or lists, or reuse of any copyrighted component of this work in other works. This is the author's accepted manuscript of a paper accepted for publication in the 2026 International Conference on Artificial Intelligence Centric Systems, Services, and Applications (AISSA), IEEE.}
\addtocounter{footnote}{-1}
\endgroup

\begin{abstract}
Large language models (LLMs) can translate SAP Adaptive Server Enterprise (ASE) Transact-SQL to Microsoft SQL Server, but a translation that compiles may still behave differently. We present VeriMig, a framework that checks each translation with four gates: deployment, a lint for remaining ASE constructs, differential execution against a reviewed reference translation, and data reconciliation. Only the first two gates give feedback to the model's repair loop, so the references never shape the translations they score. We contribute a taxonomy of 15 categories of dialect differences, a corpus of 46 development cases and 6 held-out procedures, and an evaluation of 5 locally hosted code models. Without an ASE server, expected behaviour comes from reference translations; 14 rely on documented, not executed, ASE semantics. For the strongest local model, agreement with the references rises from 53.0\% with a plain prompt to 81.1\% with a checklist of known dialect differences and 87.9\% with the repair loop. The checklist improves all five local models; the further gain from repair is not significant. Of the plain-prompt translations, 40.2\% compile and pass the lint yet disagree with the reference, and on the held-out procedures agreement is 33.3\% with the plain prompt and 66.7\% with the repair loop. A hosted reference model reaches 97.0\% with the plain prompt and 100.0\% with the checklist, so these failures are mainly a property of smaller local models. A fault-injection study shows that only a per-row hash over an unambiguous row encoding detects every tested data fault. All artifacts are released.
\end{abstract}


\section{Introduction}
Many organisations still run business-critical applications on SAP ASE, formerly Sybase, and a common modernisation path is migration to Microsoft SQL Server. Practitioner guidance describes this path as a sequence of assessment, planning, schema and code conversion, data movement, testing, cut-over, and tuning~\cite{manda}. Vendor tools such as SQL Server Migration Assistant (SSMA)~\cite{ssma} convert much of the schema and code, but stored procedures, triggers, and embedded SQL still need manual work, and most of the effort and risk of a migration sits there.

LLMs can help with that work, but their output is hard to trust. ASE and SQL Server both descend from the same Transact-SQL code base, so most ASE code is close to valid SQL Server code. Some of the remaining differences cause compile errors: the ASE \texttt{*=} outer join, for example, is rejected by SQL Server. Others do not. Under ASE's default settings, \texttt{WHERE col = NULL} matches NULL values, while a SQL Server procedure created with \texttt{ANSI\_NULLS ON} returns no rows for the same predicate. Concatenating a NULL with a string gives the string in ASE and NULL in SQL Server. Moving a condition on the inner table of an ASE outer join into the \texttt{WHERE} clause turns it into an inner join. A migration process that only checks whether translated code compiles will accept all of these.

This paper studies how well locally hosted LLMs translate ASE code to SQL Server and which checks are needed before their output can be used. We run the models locally because migration source code often contains business rules that organisations do not send to external services. Since no ASE server was available, all results measure agreement with reviewed reference translations; Section~III explains how the references were built and where they depend on documented ASE behaviour. The paper contributes:
\begin{enumerate}
\item A taxonomy of 15 categories of ASE-to-SQL Server differences, each labelled by how an unconverted construct shows up, and an open corpus of 46 development cases and 6 held-out procedures with reference translations (Section~III).
\item VeriMig, a translation framework with four verification gates and a repair loop that never sees the reference outcomes (Section~IV).
\item An evaluation of a rule baseline, plain and checklist prompting, and the repair loop across five model configurations, with an analysis of the failures that pass compilation (Sections V--VI).
\item A fault-injection study of the data-reconciliation checks used at cut-over, including the encoding needed for row hashes to be reliable.
\end{enumerate}
We see the benchmark and the failure analysis as the main contributions. The framework combines known techniques; its value is in how they are arranged and measured for this migration.

\section{Background and Related Work}
\textit{Migration practice and tooling.} Manda~\cite{manda} describes the drivers, a staged method, and the risks of ASE-to-SQL Server projects, and recommends record-count and integrity checks during data validation. That work is descriptive and does not measure conversion quality. VeriMig turns its conversion, testing, and validation stages into measurable checks. SSMA~\cite{ssma} and the AWS Schema Conversion Tool~\cite{awssct} convert schema and much procedural code and report what they cannot convert. Babelfish~\cite{babelfish} avoids translation by emulating Transact-SQL on another engine. SQLGlot~\cite{sqlglot} transpiles queries between dialects but does not handle ASE procedural code.

\textit{Validation of migrated objects.} SSMA also includes a tester that runs a source object on Sybase and the migrated object on SQL Server with the same inputs, and compares result sets, output parameters, and changes to table data~\cite{ssma}. This is close in spirit to our gate G3. The difference is the oracle: SSMA's tester needs a live source server, whereas VeriMig compares against reviewed reference translations, which allows testing where the source engine is not available but makes the results depend on the references being right. The two approaches are complementary, and with access to ASE the reference could be replaced by the source engine itself.

\textit{LLM-based translation.} CrackSQL~\cite{cracksql} translates SQL queries between dialects by combining rules with LLMs and reports that LLMs alone hallucinate functions and struggle with long queries. It targets query statements. VeriMig targets procedural code with cursors, transactions, error handling, and messages, and evaluates translations by execution against references rather than proposing a new translation method. For general-purpose languages, TransCoder~\cite{transcoder} evaluated translation with unit tests instead of token overlap, since surface metrics such as CodeBLEU~\cite{codebleu} track functional correctness poorly, and Pan et al.~\cite{pan} catalogue the bugs LLMs introduce when translating code, many of which compile. Open code models~\cite{codellama,deepseekcoder,qwencoder} now run on a workstation once quantized~\cite{gptq,llamacpp}.

\textit{Self-repair.} Feedback from execution or critique can improve generated code~\cite{selfdebug,reflexion,selfrefine}. We use a repair loop but limit its feedback to signals that would also exist in a real migration, where no reference is available.

\textit{Testing and equivalence.} Differential testing~\cite{mckeeman} and its database variants, such as pivoted query synthesis and query partitioning~\cite{pqs,tlp}, find bugs by comparing executions. SQL equivalence provers such as Cosette~\cite{cosette} cover declarative queries but not procedural code with cursors, messages, and errors, so we compare observed behaviour on chosen inputs.

\section{Dialect-Trap Taxonomy and Corpus}
\textit{Taxonomy.} We built the taxonomy from the ASE and SQL Server language references~\cite{saprefman,mstsql} and from the authors' migration experience. Each category is labelled by how an unconverted or naively converted construct shows up on SQL Server: \textit{compile} (C) traps fail at deployment, \textit{silent} (S) traps deploy and run but change behaviour, \textit{deprecation} (D) traps behave the same but use features scheduled for removal, and \textit{control} (K) cases contain portable code and measure harmful edits. Table~I lists the categories.

\begin{table}[t]
\caption{Taxonomy of dialect differences and corpus. Obs.\ = how an unconverted construct shows up (C = compile error, S = silent behaviour change, D = deprecated, K = control, M = mixed, held out).}
\label{tab:taxonomy}
\centering
\footnotesize
\begin{tabular}{@{}>{\raggedright\arraybackslash}p{0.66\columnwidth}cc@{}}
\toprule
Category & Cases & Obs. \\
\midrule
Legacy *= / =* outer joins and inner-table restrictions & 4 & C/S \\
Cursor status globals and cursor statement syntax & 2 & S \\
COMPUTE / COMPUTE BY report clauses & 1 & C \\
RAISERROR argument forms and error-number ranges & 2 & C \\
Double-quoted string literals vs.\ QUOTED\_IDENTIFIER & 2 & C \\
PRINT with \%n! substitution arguments & 2 & C \\
= NULL comparisons and NULL in string concatenation & 5 & S \\
Transact-SQL GROUP BY extension\newline(non-grouped select columns) & 2 & C \\
Unbracketed HOLDLOCK and (index name) hints & 4 & C \\
ASE-only built-ins (str\_replace, ...) & 4 & C/S \\
Unsigned, bigdatetime, unichar/univarchar and LOB types & 7 & C/D \\
Lock schemes and storage clauses in DDL & 3 & C \\
Chained mode and transaction-state globals & 2 & C \\
Empty-string-as-blank semantics & 1 & S \\
Portable code (measures harmful over-editing) & 5 & K \\
Held-out multi-trap procedures (written after the checklist was frozen) & 6 & M \\
\midrule
Total & 52 & \\
\bottomrule
\end{tabular}
\end{table}

\begin{figure}[t]
\centering
\includegraphics[width=257.5bp]{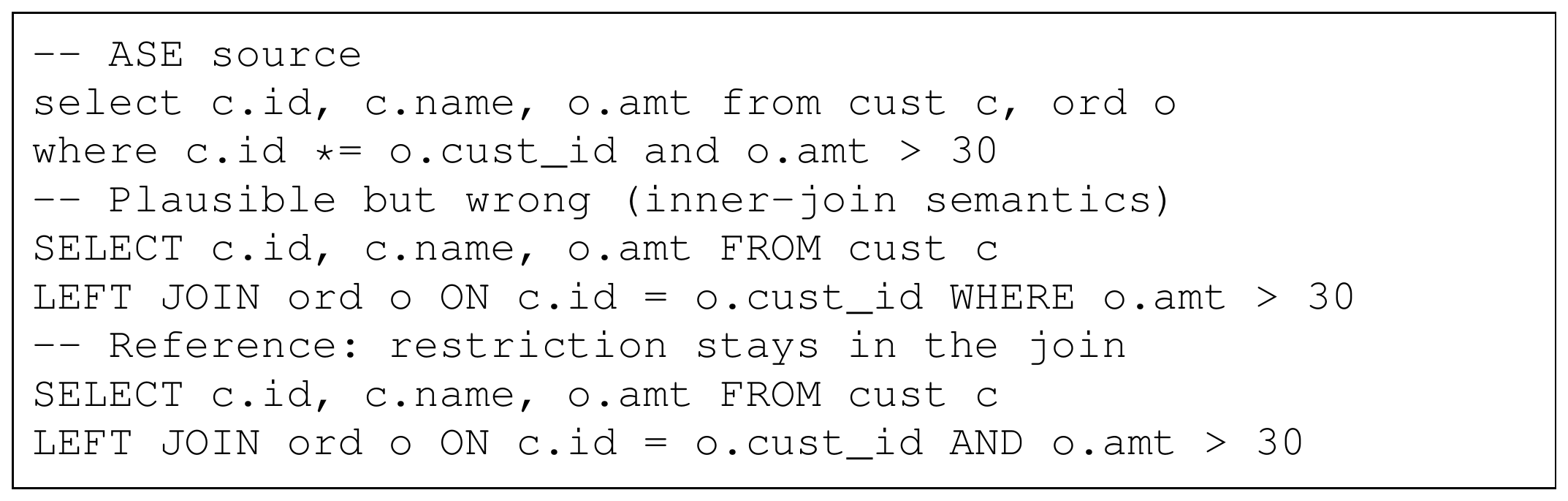}
\caption{A silent outer-join case (C02).}
\label{fig:c02}
\end{figure}

\textit{Corpus.} Each case contains the ASE source object that a converter sees, a SQL Server setup script with tables and data, a reviewed reference translation, and two to four calls whose outcomes define the expected behaviour. The calls exercise NULL arguments, empty tables, missing keys, and edge values such as month-end dates. The development corpus has 46 cases, of which 11 are silent and 5 are controls; each isolates one difference and is short. Two cases encode a migration policy rather than a single correct behaviour (the result shape that replaces \texttt{COMPUTE BY}, and whether to keep ASE's rule that an empty string is stored as a space); they are scored on G1 and G2 only. A further 6 held-out procedures of 7 to 22 lines, each combining two to five categories (for example a funds transfer and a batched purge), were written after the checklist used in prompts was frozen; a hash of the checklist text is recorded with the runs. All cases were written by the authors.

Fig.~1 shows a silent case. The ASE procedure keeps customers without large orders. A translation that moves \texttt{o.amt > 30} into \texttt{WHERE} compiles, passes the lint, and drops them.

\textit{Reference translations.} Every reference must deploy on SQL Server and produce its outcomes before a run starts; otherwise the run stops. For 14 cases the expected behaviour depends on ASE-specific semantics, which we checked against the official ASE manuals~\cite{asetsqlug,aserefman} under default settings: a string concatenated with NULL keeps the string; with \texttt{ansinull off}, the default, \texttt{= NULL} is true for NULL values, also in \texttt{IF} statements; a \texttt{*=} join keeps the outer rows that meet the statement's restrictions; extended columns in \texttt{GROUP BY} and in scalar aggregates return every row; \texttt{str\_replace} with a NULL replacement deletes the pattern; and \texttt{hextoint} and \texttt{inttohex} behave as the references assume, except that the manuals do not state the letter case of \texttt{inttohex} output (C33 assumes upper case). The artifact links each case to the manual page it relies on. The check also showed that ASE stores an empty string as a single space; one input in C13 relied on that rule and was replaced. These cases were not executed on ASE, so for them the results show agreement with a documentation-checked reference, not demonstrated preservation of ASE behaviour.

\begin{figure}[t]
\centering
\includegraphics[width=226.9bp]{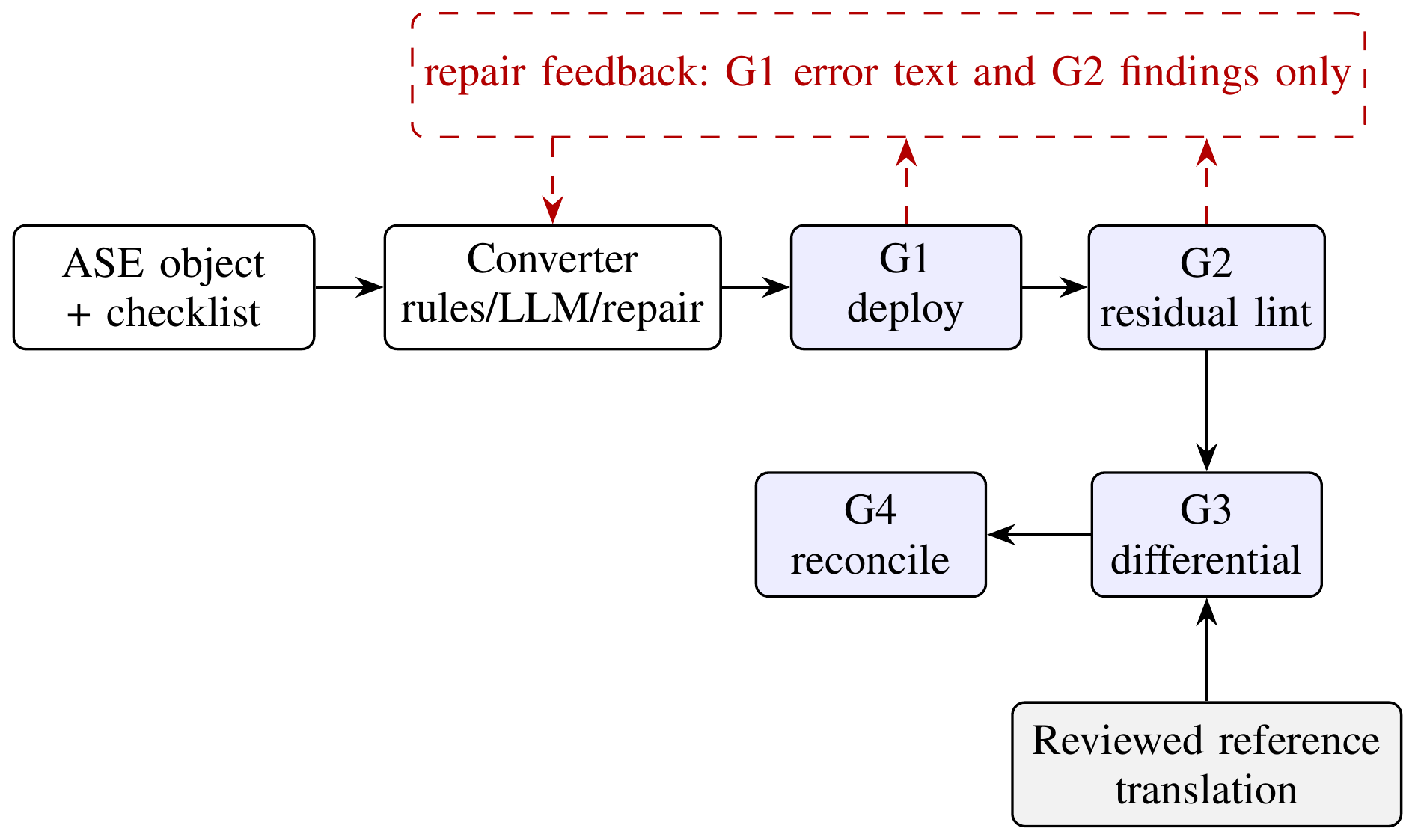}
\caption{VeriMig pipeline. Dashed arrows show the only feedback the repair loop receives; the reference used by G3 never reaches the converter.}
\label{fig:pipeline}
\end{figure}

\begin{algorithm}[t]
\caption{Oracle-separated repair loop}
\label{alg:repair}
\begin{algorithmic}[1]
\Require ASE object $s$, model $M$, checklist $T$, budget $K$
\State $h \gets [\textsc{System}(T), \textsc{User}(s)]$
\For{$i = 1$ \textbf{to} $K$}
\State $c \gets \textsc{Extract}(M(h))$
\State $(ok_1, e) \gets \mathrm{G1}(c)$; $(ok_2, f) \gets \mathrm{G2}(c)$
\If{$ok_1 \land ok_2$} \textbf{break}
\EndIf
\State $h \gets h \| [c, \textsc{Feedback}(e, f)]$ \Comment{no G3 signal}
\EndFor
\State \Return $c$ \Comment{then scored once by G1--G3}
\end{algorithmic}
\end{algorithm}

\section{The VeriMig Framework}
Fig.~2 shows the pipeline. Each ASE object is paired with the checklist of known differences, translated by a converter, and checked by four gates. We study four converters: a deterministic rule baseline, an LLM with a plain prompt, an LLM with the checklist added to the prompt, and the same LLM with a repair loop.

\textbf{G1 (deploy).} The candidate is executed batch by batch in a new SQL Server database after the case setup. Session options are fixed (\texttt{ANSI\_NULLS}, \texttt{QUOTED\_IDENTIFIER}, and \texttt{CONCAT\_NULL\_YIELDS\_NULL} on), matching current client defaults.

\textbf{G2 (residual lint).} Eighteen pattern rules detect ASE constructs that should not remain after translation, such as \texttt{*=}, \texttt{@@sqlstatus}, \texttt{\%1!} placeholders, unbracketed lock hints, unsigned and \texttt{big*} types, and lock-scheme clauses. Error-level findings fail the gate; deprecated but valid types are recorded as warnings. Some silent categories, such as the GROUP BY extension and NULL concatenation, cannot be detected by patterns.

\textbf{G3 (differential).} The reference and the candidate are deployed in separate databases with the same setup, and every call runs in both. The candidate passes if, for every call, the following match: all result sets in order (rows are compared as multisets only when a case declares that order does not matter), with exact values and no rounding; the procedure's return code, captured by wrapping each single-procedure call; whether an error was raised and its message text; informational messages, where the case declares them; and the transaction state after the call (\texttt{@@TRANCOUNT} and \texttt{XACT\_STATE()}). After the last call, the final contents of every user table must also match, so side effects that no call selects are still checked; \texttt{rowversion} columns are excluded because their values are database counters. Column names and error numbers are not compared, since a correct translation may rename an output column or use a different user error number. Every procedure with output parameters has calls that read them back, which an automated test enforces. Interface metadata, meaning each procedure's parameter names, types, and output flags and the column types of each result set, is compared with the reference and reported separately, because a correct translation may legitimately widen a type (for example, \texttt{unsigned int} to \texttt{bigint}). The comparison shows agreement on the chosen inputs; it is not a proof of equivalence.

\textbf{G4 (reconcile).} During data movement, VeriMig compares source and target tables. We evaluate four detectors: row counts; SQL Server's aggregate checksum, \texttt{CHECKSUM\_AGG(BINARY\_CHECKSUM(*))}, which combines a 32-bit checksum per row into one value by an algorithm Microsoft does not document in detail; and two per-row SHA-256 hashes. The naive hash joins column values with a separator and writes NULL as a marker string, which is ambiguous: NULL and the text \texttt{<NULL>} produce the same input, as do (\texttt{A|B}, \texttt{C}) and (\texttt{A}, \texttt{B|C}). The unambiguous hash writes each column as \texttt{N;} for NULL or \texttt{V}\textit{length}\texttt{:}\textit{value}\texttt{;} otherwise, converts values with \texttt{nvarchar(max)} so nothing is truncated, and uses explicit conversion styles for date, time, and money columns. Distinct rows therefore always produce distinct hash inputs. Rows are compared as a multiset of (key, hash) pairs, so missing and duplicate keys are also found.

\textbf{Oracle-separated repair.} Algorithm~1 gives the repair loop. It receives only the SQL Server error text from G1 and the remaining ASE constructs from G2, never G3 outcomes. In a real migration there is no reference for a customer's procedure, and keeping G3 out of the loop prevents the measured agreement from being tuned against the evaluation signal.

\section{Experimental Setup}
\textit{Research questions.} \textbf{RQ1:} How often do translations from each converter deploy, pass the lint, and agree with the reference? \textbf{RQ2:} What share of translations passes G1 and G2 but fails G3? \textbf{RQ3:} Which categories remain hard, and where do the remaining failures come from? \textbf{RQ4:} How do model size and quantization affect agreement and latency on local hardware? \textbf{RQ5:} Which reconciliation checks detect injected data faults?

\textit{Platform.} All experiments ran on one Mac Studio (Apple M5 Max) with 64 GB of unified memory (18 (6 Super and 12 Performance) cores) under macOS 27.0.1 (26A434). SQL Server 2022 Developer Edition (build 16.0.4295.3 CU27) ran in Docker 29.8.2 as the \texttt{amd64} image \texttt{mcr.microsoft.com/mssql/server} (digest \texttt{sha256:4402d880dd4c}) under Rosetta emulation. Models were served by Ollama~\cite{ollama}, which uses llama.cpp~\cite{llamacpp}. We evaluate 5 configurations from two model families~\cite{qwencoder,deepseekv2}: Qwen2.5-Coder at 7B, 14B, and 32B with 4-bit quantization (Q4\_K\_M), the 32B model with 8-bit quantization (Q8\_0), and DeepSeek-Coder-V2 Lite, a 16B mixture-of-experts model with 4-bit quantization (Q4\_0). Model digests are recorded in the artifact. As a reference point we also ran one hosted model, claude sonnet 5 5, through its API with the same prompts and converters. The corpus is synthetic, so no confidential code was sent. The API has no seed parameter, and the hosted model is excluded from model selection and from the per-model tests.

\textit{Converters.} The rule baseline applies 22 regular-expression rewrites and normalises quotes; it covers the lint-visible categories and deliberately does not restructure joins or grouping, so it is a lower bound rather than a substitute for a commercial converter. The plain prompt asks for a translation that preserves behaviour. The checklist prompt adds one line per G2 rule and three lines for silent categories that the lint cannot detect. The repair loop runs Algorithm~1 with $K = 3$. For the local models, temperature is 0.2 with fixed seeds; each LLM configuration runs three times per case; the rule baseline is deterministic and runs once. The held-out set therefore has 276 graded runs: 6 procedures, each translated by 5 models with 3 LLM converters 3 times (270), plus 6 rule-baseline runs.

\textit{Prompts.} Both prompts share the instruction below (shortened); the full text is in the artifact.
\begin{Verbatim}[frame=single,fontsize=\scriptsize]
You are an expert database migration engineer.
Translate SAP ASE (Sybase) Transact-SQL into
Microsoft SQL Server 2022 Transact-SQL. Preserve
the runtime behaviour of the original exactly
(same result sets, same NULL handling, same
errors raised). Keep object names unchanged.
Return only the translated code in a single
sql block.
\end{Verbatim}

\textit{Metrics.} G1 and G2 rates are computed over all cases and G3 agreement over cases scored differentially. The \textit{silent rate} is the share of differential runs that pass G1 and G2 but fail G3. The three seeds gave the same G3 outcome in 97.9\% of case and configuration pairs, so we treat the case, not the run, as the unit of analysis: intervals are 95\% bootstrap confidence intervals (CIs) over cases (10,000 resamples)~\cite{efron}, and paired comparisons use the exact McNemar test~\cite{mcnemar} on per-case majority outcomes. Latency is the wall-clock time of the model calls for one case; for the repair loop it also includes the G1 and G2 checks between attempts, but never G3.

\textit{Model selection.} The ``strongest model'' is chosen from the results, as the configuration with the highest agreement for the repair loop. Statistical tests on that model are therefore exploratory. To show that the main result does not depend on this choice, we also test the checklist effect for every model, with Holm correction across models.

\textit{Test adequacy.} To measure how well the inputs detect behaviour changes, we applied 23 mutation operators to the reference translations, each making one small change of the kind seen in failed translations (for example \texttt{IS NULL} to \texttt{= NULL}, a left join to an inner join, removing an \texttt{ISNULL}, widening a comparison, narrowing a type, changing an error message, or dropping a \texttt{COMMIT}). This gives 80 mutants. A mutant is detected if it fails G1 or G3 against the unchanged reference; we inspected every mutant that was not detected.

\textit{G4 protocol.} A seeded 2,000-row table with Unicode names, names containing the separator character, 4-decimal money values, microsecond timestamps, and nullable text values of up to 6,000 characters is loaded as the source. For each fault type and each of 30 trials, the target receives one injected fault. Most faults change one row; swapping amounts between two rows changes two. Four faults are aimed at the naive encoding: a NULL replaced by the text \texttt{<NULL>}, a value moved across the separator between two columns, a change at the end of a value longer than 4,000 characters, and one row's key replaced by another row's key. Clean trials measure false positives. Source and target are both on SQL Server, so the study measures detector sensitivity, not cross-engine extraction.

\section{Results}
\textit{RQ1: gate pass rates.} Table~II reports every configuration. For the strongest model (Qwen2.5C-32B-Q8), agreement with the references is 53.0\% with the plain prompt, 81.1\% with the checklist, and 87.9\% with the repair loop; the rule baseline reaches 56.8\%. Deployment succeeds in 93.5\% of plain-prompt runs and 100.0\% of repair-loop runs. The checklist accounts for most of the gain. For this model it adds +28.0 points (95\% CI [+12.1, +43.2]; cases correct only with the plain prompt versus only with the checklist: 2/15, Holm-adjusted $p = 0.005$), while the repair loop adds +6.8 points ([+0.0, +15.9]; $p = 0.250$). Because this model was selected from the results, we also tested every model: the checklist raised agreement for 5 of 5 models, by +11.4 to +28.0 points, and the gain was significant after Holm correction for 4 of 5. The repair loop ran in 6.2\% of repair-loop runs.

\begin{table*}[t]
\caption{Gate pass rates per configuration (\%). G3 is agreement with the reference over differential cases with a 95\% case-level bootstrap interval; \textit{Silent} = passes G1 and G2 but fails G3; \textit{Ctrl} = portable control cases left behaviourally intact.}
\label{tab:gates}
\centering
\footnotesize
\begin{tabular}{@{}llrrrrrrrr@{}}
\toprule
Converter & Model & G1 & G2 & G3 equiv.\ [95\% CI] & Silent & Ctrl & Attempts & Latency (s) & Tok/s \\
\midrule
Rule baseline & -- & 67.4 & 71.7 & 56.8 [40.9, 70.5] & 9.1 & 100.0 & 1.00 & 0.0 & -- \\
Plain prompt & Qwen2.5C-7B & 81.9 & 91.3 & 49.2 [34.8, 63.6] & 34.1 & 100.0 & 1.00 & 0.5 & 106.2 \\
Plain prompt & Qwen2.5C-14B & 95.7 & 100.0 & 70.5 [56.8, 83.3] & 25.0 & 100.0 & 1.00 & 1.0 & 54.5 \\
Plain prompt & Qwen2.5C-32B-Q4 & 95.7 & 100.0 & 59.1 [44.7, 73.5] & 36.4 & 60.0 & 1.00 & 2.0 & 25.2 \\
Plain prompt & Qwen2.5C-32B-Q8 & 93.5 & 100.0 & 53.0 [38.6, 67.4] & 40.2 & 60.0 & 1.00 & 3.0 & 15.8 \\
Plain prompt & DSCv2-Lite-16B & 67.4 & 79.7 & 35.6 [22.0, 50.0] & 31.8 & 100.0 & 1.00 & 0.3 & 195.7 \\
Plain prompt & Claude Sonnet 5.5 (hosted) & 99.3 & 100.0 & 97.0 [91.7, 100.0] & 2.3 & 100.0 & 1.00 & 5.0 & 96.2 \\
Checklist prompt & Qwen2.5C-7B & 87.7 & 89.9 & 73.5 [59.8, 85.6] & 15.2 & 100.0 & 1.00 & 0.5 & 105.8 \\
Checklist prompt & Qwen2.5C-14B & 100.0 & 100.0 & 81.8 [70.5, 93.2] & 18.2 & 100.0 & 1.00 & 1.0 & 54.1 \\
Checklist prompt & Qwen2.5C-32B-Q4 & 97.1 & 97.8 & 81.1 [68.9, 91.7] & 13.6 & 73.3 & 1.00 & 1.9 & 25.1 \\
Checklist prompt & Qwen2.5C-32B-Q8 & 97.8 & 95.7 & 81.1 [68.9, 91.7] & 12.1 & 80.0 & 1.00 & 3.0 & 15.8 \\
Checklist prompt & DSCv2-Lite-16B & 88.4 & 90.6 & 62.9 [48.5, 76.5] & 24.2 & 80.0 & 1.00 & 0.3 & 187.5 \\
Checklist prompt & Claude Sonnet 5.5 (hosted) & 100.0 & 100.0 & 100.0 [100.0, 100.0] & 0.0 & 100.0 & 1.00 & 3.1 & 74.7 \\
Repair loop & Qwen2.5C-7B & 99.3 & 97.8 & 73.5 [59.8, 85.6] & 24.2 & 100.0 & 1.18 & 2.2 & 105.3 \\
Repair loop & Qwen2.5C-14B & 100.0 & 100.0 & 81.8 [70.5, 93.2] & 18.2 & 100.0 & 1.00 & 2.3 & 54.1 \\
Repair loop & Qwen2.5C-32B-Q4 & 100.0 & 100.0 & 86.4 [75.0, 95.5] & 13.6 & 100.0 & 1.05 & 3.5 & 25.2 \\
Repair loop & Qwen2.5C-32B-Q8 & 100.0 & 100.0 & 87.9 [77.3, 96.2] & 12.1 & 100.0 & 1.07 & 4.7 & 15.8 \\
Repair loop & DSCv2-Lite-16B & 92.8 & 95.7 & 67.4 [53.8, 81.1] & 24.2 & 80.0 & 1.22 & 2.0 & 183.6 \\
Repair loop & Claude Sonnet 5.5 (hosted) & 100.0 & 100.0 & 100.0 [100.0, 100.0] & 0.0 & 100.0 & 1.01 & 4.6 & 72.1 \\
\bottomrule
\end{tabular}
\end{table*}

\begin{table}[t]
\caption{Agreement with the references (\%) by category type, for the strongest model.}
\label{tab:cattype}
\centering
\footnotesize
\begin{tabular}{@{}lrrrr@{}}
\toprule
Category type & Rules & Plain & Checklist & Repair loop \\
\midrule
Compile-visible & 57.1 & 51.2 & 77.4 & 81.0 \\
Silent & 30.0 & 50.0 & 90.0 & 100.0 \\
Control & 100.0 & 60.0 & 80.0 & 100.0 \\
\bottomrule
\end{tabular}
\end{table}

\begin{table}[t]
\caption{Cases that most often passed G1 and G2 but failed G3, for the strongest model: failing runs out of runs per converter, and where the first difference appeared.}
\label{tab:cases}
\centering
\footnotesize
\begin{tabular}{@{}llrrrl@{}}
\toprule
Case & Category & Plain & Checklist & Repair & Differs in \\
\midrule
C10 & grouping & 3/3 & 3/3 & 3/3 & rows \\
C29 & legacy\_outer\_join & 3/3 & 3/3 & 3/3 & rows \\
C35 & datatypes & 3/3 & 3/3 & 3/3 & error \\
C36 & datatypes & 3/3 & 3/3 & 3/3 & error \\
C28 & grouping & 0/3 & 3/3 & 3/3 & rows \\
C18 & transactions & 3/3 & 1/3 & 1/3 & rows \\
C06 & quoting & 3/3 & 0/3 & 0/3 & rows \\
C09 & null\_semantics & 3/3 & 0/3 & 0/3 & rows \\
\bottomrule
\end{tabular}
\end{table}

A larger model does not help without the checklist. With the plain prompt, the 14B model scores higher than both 32B variants. The 32B models tend to translate line by line and keep ASE semantics wherever the code still compiles; in a few runs they also placed \texttt{GO} inside a procedure body, which ends the procedure early (13.0\% of plain-prompt deployment failures). The prompt asks for \texttt{GO} between batches, which may encourage this. With the checklist, the 14B and both 32B models score within one point of each other; the 32B models score highest only with the repair loop, and the 4-bit and 8-bit variants differ by less than their intervals, so the data do not distinguish them.

\textit{RQ2: failures that pass compilation.} For the strongest model, 43.1\% of the plain-prompt translations that deployed disagreed with the reference. Overall, 40.2\% of its plain-prompt runs and 12.1\% of its repair-loop runs passed G1 and G2 but failed G3. A pipeline that checks only compilation and lint would accept these translations. With the repair loop, 100.0\% of the model's remaining failures are of this kind.

\textit{RQ3: where the failures come from.} Table~III splits agreement by category type. With the checklist, which names the silent categories, the strongest model reaches 100.0\% on cases labelled silent (plain prompt: 50.0\%) but 81.0\% on cases labelled compile (plain prompt: 51.2\%). The remaining errors come from translating constructs that SQL Server rejects as written. The model replaces them with code that compiles but behaves differently: the GROUP BY extension becomes grouping or partitioning by row (C10, C28), a right outer join keeps the wrong table (C29), unsigned types become signed types of the same width and overflow on large values (C35, C36), and the transaction-mode check becomes \texttt{@@TRANCOUNT = 0}, which differs only under implicit transactions (C18). For this model, all of these errors (100.0\%) were already present in the first translation and were not introduced by the repair loop. Across all models, the loop ran in 49 runs; 23 of them ended in agreement, 12 ended in a translation that passed G1 and G2 but failed G3, and 14 still failed G1 or G2.

\textit{Error analysis.} Table~IV lists the cases that most often passed G1 and G2 but failed G3. Two further patterns appear across models. A rewrite can avoid a lint rule while keeping the error: one model translated \texttt{mgr\_id = null} as \texttt{mgr\_id = convert(int, null)}, which the lint does not match and which still returns no rows (C08). Error handling is also fragile: \texttt{raiserror (20001, 16, 1, ...)} raises SQL Server's built-in replication message 20001 instead of the intended text, and \texttt{THROW} rejects ASE's user-error numbers (C05).

\textit{Test adequacy and interfaces.} The original inputs detected 61 of 80 mutants. We inspected every survivor. Some were equivalent mutants that no input can reveal, some changed a return code after a raised error, which G3 does not capture because the driver reports the error and drops the later result, and the rest showed missing boundary inputs: no order or sum exactly at a threshold, no transfer of the full balance, and only Latin characters in Unicode columns. We added inputs for those cases and re-scored all stored translations with them. The final inputs detect 70 of 80 mutants, or 94.6\% of the 74 that are not equivalent (Table~V). No local-model translation that passed G3 differed from its reference in interface metadata (0/1404). All 79 interface differences, mostly changed result column types and one procedure's parameter type, occurred in translations that also failed G3 (45) or in the two policy cases (34).

\begin{table}[t]
\caption{Mutants of the reference translations that the inputs did not detect, by reason.}
\label{tab:mutants}
\centering
\footnotesize
\begin{tabular}{@{}>{\raggedright\arraybackslash}p{0.68\columnwidth}r@{}}
\toprule
Reason & Mutants \\
\midrule
Return code after a raised error is not captured (G3 limitation) & 4 \\
Lock hint; no effect in a single session (equivalent) & 3 \\
Cursor only sums values; order cannot matter (equivalent) & 1 \\
Rows are re-sorted by the final query (equivalent) & 1 \\
Batch size of a purge loop; same rows deleted (equivalent) & 1 \\
\bottomrule
\end{tabular}
\end{table}

\begin{figure}[t]
\centering
\includegraphics[width=233.3bp]{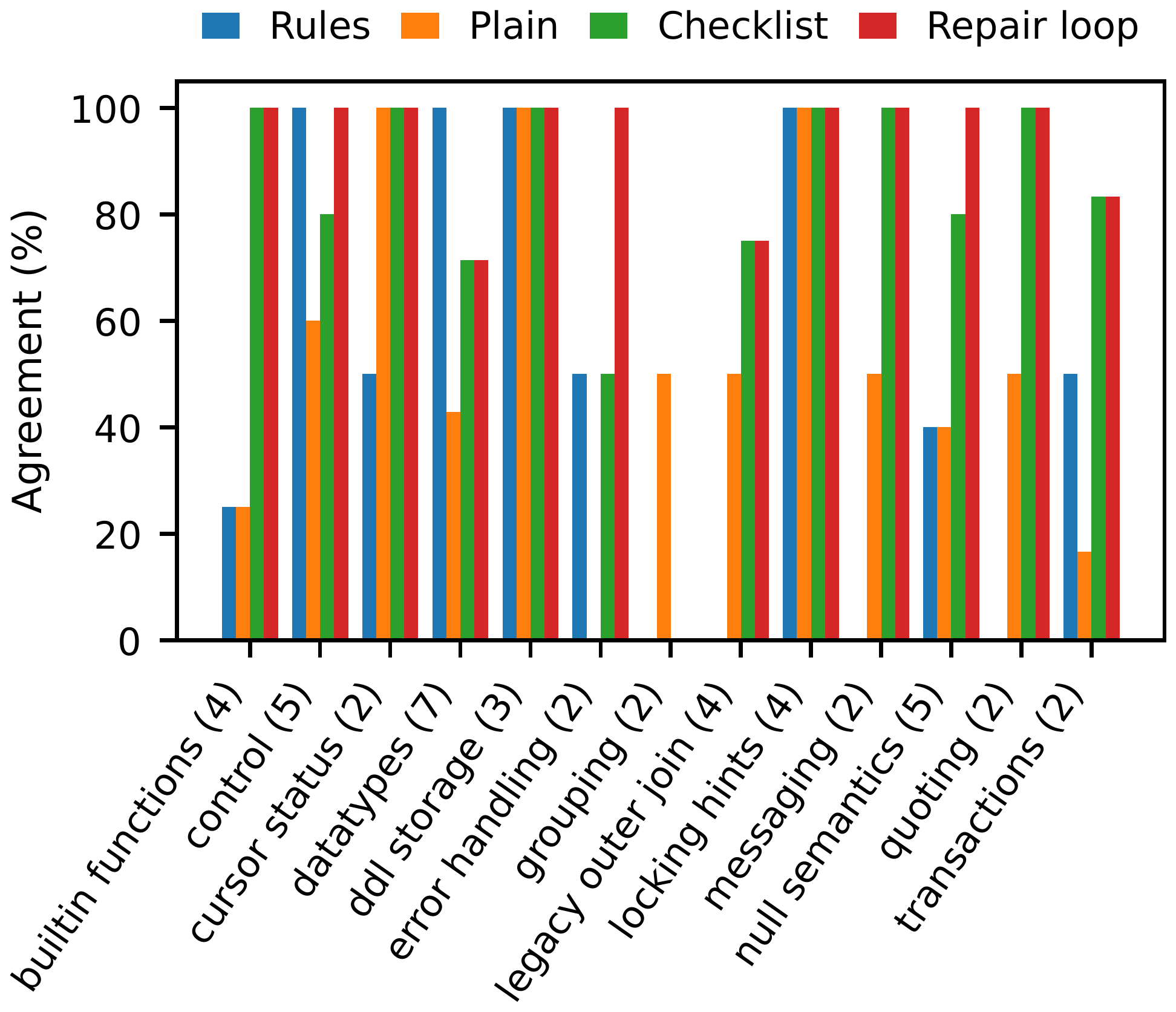}
\caption{Agreement with the references by category for the strongest model; the number of cases is in parentheses.}
\label{fig:bycat}
\end{figure}

\begin{figure}[t]
\centering
\includegraphics[width=243.6bp]{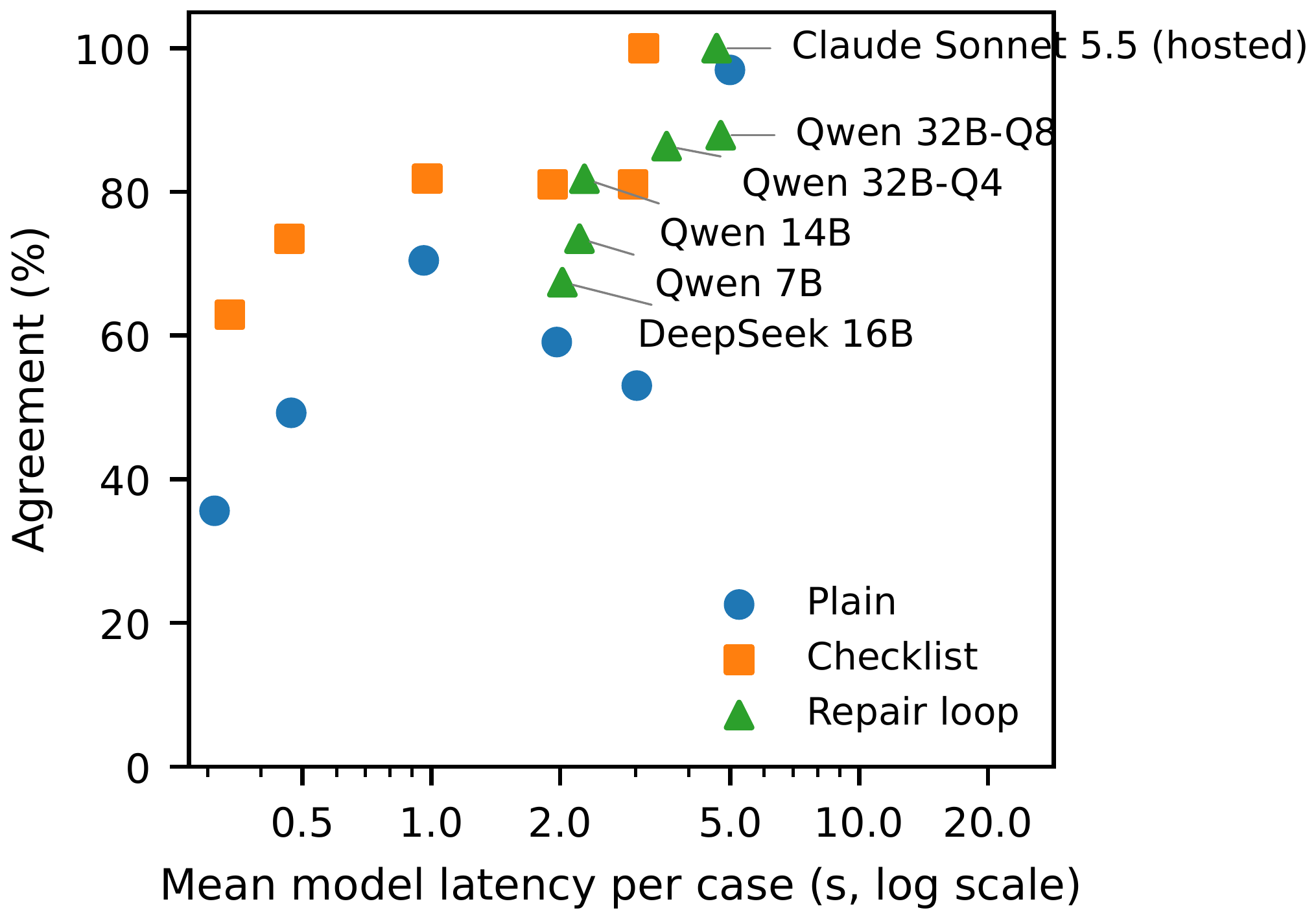}
\caption{Agreement versus mean model latency per case; labels mark the repair-loop result of each model.}
\label{fig:latency}
\end{figure}

\textit{Hosted reference model.} The hosted model reaches 97.0\% with the plain prompt (95\% CI [91.7, 100.0]), 100.0\% with the checklist ([100.0, 100.0]), and 100.0\% with the repair loop ([100.0, 100.0]); 2.3\% of its plain-prompt runs pass G1 and G2 but fail G3. On the held-out procedures it reaches 100.0\% and 100.0\%.

\textit{Held-out procedures.} On the 6 held-out procedures (330 graded runs), the strongest model reaches 33.3\% with the plain prompt (95\% CI [0.0, 66.7]), 66.7\% with the checklist ([33.3, 100.0]), and 66.7\% with the repair loop ([33.3, 100.0]); the rule baseline reaches 33.3\%. The checklist also helps on code it was not written from, but with six procedures the intervals are wide, and these results are preliminary. The two procedures the strongest model never translated correctly failed on details. In the regional report, every run translated both outer joins and all NULL tests correctly but raised the wrong error: one used \texttt{RAISERROR(20010, ...)}, which SQL Server maps to a built-in replication message, and two kept the \texttt{!} of ASE's \texttt{\%1!} placeholder in the message. In the department view, every run placed \texttt{GO} inside the procedure, so its second query was lost, and one run also grouped by row. The repair loop mattered only for the weakest model: Qwen2.5C-7B needed 2.3 attempts per procedure on average, which raised deployment from 16.7\% to 50.0\% and agreement from 0.0\% to 27.8\%. The strongest model's translations never needed repair (0.0\%).

\textit{RQ4: size, quantization, and latency.} Fig.~4 plots agreement against mean model latency per case. With the repair loop, the 14B model is slightly less accurate than the 32B models at lower latency, and DeepSeek-Coder-V2 Lite scores lowest under every converter. Every configuration translates a case in seconds on one workstation.

\textit{RQ5: reconciliation.} Table~VI gives detection rates per fault type. Over the standard faults, row counts detect 25.0\% (60/240; 95\% CI [19.9, 30.8]), the aggregate checksum 87.5\% ([82.7, 91.1]), the naive row hash 100.0\% ([98.4, 100.0]), and the unambiguous row hash 100.0\% ([98.4, 100.0]), with 0 false positives on clean trials. Row counts only see faults that change the number of rows, so truncation, character-set loss, rounding, and precision loss all pass a count-only check. The aggregate checksum misses values swapped between two rows, which is consistent with an order-insensitive combination of row checksums. On the adversarial faults the naive hash detects 25.0\% and the unambiguous hash 100.0\%: the naive encoding missed every trial in which a NULL became the text \texttt{<NULL>}, a value moved across the separator, or a value changed after its first 4,000 characters, and found only the duplicated key. The unambiguous hash took a median of 46 ms for the 2,000-row table on both sides, against 25 ms for the naive hash. These rates hold for the tested faults only; each fault type is weighted equally, so they are not estimates of detection rates in a real migration.

\begin{table}[t]
\caption{G4 detection rate (\%) per fault type over $n$ trials each. \textit{Rows}: target rows the fault changes; \textit{clean} gives false positives. Detectors: row count, aggregate checksum, naive row hash, unambiguous row hash. The last four faults are adversarial cases for the naive encoding.}
\label{tab:g4}
\centering
\footnotesize
\begin{tabular}{@{}lrrrrrr@{}}
\toprule
Fault & $n$ & Rows & Count & Aggr. & Naive & Unamb. \\
\midrule
clean & 30 & 0 & 0.0 & 0.0 & 0.0 & 0.0 \\
drop\_row & 30 & 1 & 100.0 & 100.0 & 100.0 & 100.0 \\
dup\_row & 30 & 1 & 100.0 & 100.0 & 100.0 & 100.0 \\
truncate\_text & 30 & 1 & 0.0 & 100.0 & 100.0 & 100.0 \\
charset\_loss & 30 & 1 & 0.0 & 100.0 & 100.0 & 100.0 \\
money\_round & 30 & 1 & 0.0 & 100.0 & 100.0 & 100.0 \\
ts\_precision & 30 & 1 & 0.0 & 100.0 & 100.0 & 100.0 \\
null\_to\_empty & 30 & 1 & 0.0 & 100.0 & 100.0 & 100.0 \\
swap\_amounts & 30 & 2 & 0.0 & 0.0 & 100.0 & 100.0 \\
\midrule
null\_to\_literal & 30 & 1 & 0.0 & 100.0 & 0.0 & 100.0 \\
delimiter\_shift & 30 & 1 & 0.0 & 100.0 & 0.0 & 100.0 \\
long\_value\_tail & 30 & 1 & 0.0 & 100.0 & 0.0 & 100.0 \\
key\_collision & 30 & 1 & 0.0 & 100.0 & 100.0 & 100.0 \\
\midrule
Median ms & & & 1 & 3 & 25 & 46 \\
\bottomrule
\end{tabular}
\end{table}

\section{Discussion and Threats to Validity}
\textit{Implications for practice.} Compilation and lint are weak acceptance checks for LLM-translated database code. Once the obvious constructs are gone, most remaining errors are the kind neither check can see, and a model can rewrite a flagged construct into an equivalent one that the lint does not flag. Three practices follow from our results. First, give the model the dialect differences explicitly; the checklist helped more than a larger model or a repair loop. Second, treat code that replaces a construct SQL Server rejects as high risk, because that is where the strongest model's remaining errors were; such objects need differential tests or review before cut-over. Third, reconcile migrated data with per-row hashes over an unambiguous encoding; counts, aggregate checksums, and naive encodings all missed tested faults. All of this runs on one workstation with local models, so source code does not leave the organisation.

\textit{Model capability and corpus difficulty.} The hosted reference model agreed with the references on 97.0\% of development cases with the plain prompt, on all of them with the checklist, and on every held-out procedure. The failures studied here are therefore mainly a property of the smaller models that can run on local hardware, and the corpus is not difficult enough to separate stronger models. We also cannot rule out that these well-documented dialect differences appear in the hosted model's training data. For organisations whose code cannot leave their network, the gates remain necessary; measuring the error rate of stronger models needs larger, independently written procedures.

\textit{Source-engine validity.} G3 compares each candidate with a SQL Server reference translation, not with the ASE source. For 14 cases the expected behaviour comes from the ASE manuals rather than execution on ASE. We checked each against the manual page it relies on, but the audit described below found one reference that was wrong, and one assumption (the letter case of \texttt{inttohex}) is not documented. Our results therefore measure agreement with reviewed references. Running the corpus on a specified ASE version with documented server settings is the most important next step.

\textit{Oracle errors.} We checked every failure that passed G1 and G2, and every outcome that changed when inputs were added, by hand. This found one reference that contradicted ASE's rule for NULL concatenation (C06) and one added input that compared byte length where only content mattered (C16). We corrected both and re-scored the stored translations without regenerating them. After the reviews, we also replaced a comparison that rounded numbers to six decimal places with exact comparison and extended G3 to return codes, transaction state, and final table contents; all stored translations were re-scored with the corrected gate.

\textit{Behavioural contract.} G3 compares error message text exactly, which may reject a translation whose error is acceptable to a user but worded differently. It does not test concurrency, so a lock hint mapped to \texttt{NOLOCK} passes if results match; such translations need review.

\textit{Corpus and generalisation.} All cases are synthetic and were written by the authors, who also wrote the checklist, so the development results for the checklist are an upper bound. The held-out procedures were written after the checklist was frozen, but they are few, short, and by the same authors. Each case runs on two to four inputs; the mutation study shows how many seeded changes these inputs detect, but a translation can still agree on them and differ on others. Independently written procedures of production size are needed before drawing conclusions about real migrations.

\textit{Baselines and models.} The rule baseline is a lower bound. SSMA was not evaluated: its converter runs on Windows, and its tester needs a live Sybase server, which we did not have.

\textit{Statistics.} The strongest model was selected from the results, so tests on it are exploratory; the per-model tests in Section~VI do not depend on this choice. Seeds rarely changed outcomes (97.9\% agreement), so intervals are computed over cases.

\textit{Reconciliation.} Source and target tables are both on SQL Server, so the study does not cover cross-engine extraction or type conversion, and the fault mix is our choice.

\section{Conclusion}
LLMs can translate much of an ASE code base to SQL Server, but a translation that compiles is often wrong in ways that only execution shows. In our study, an explicit checklist of dialect differences improved every local model, a repair loop added little, and nearly all remaining errors passed compilation and lint. A hosted model made almost none of these errors, which shows both how much depends on model capability and that harder benchmarks are needed. VeriMig makes these errors visible by comparing each translation with a reviewed reference on several inputs and by reconciling migrated data with an unambiguous row hash. Future work will validate the references on a live ASE server, add SSMA as a baseline, and extend the corpus with independently written production procedures.

\section*{Artifact Availability}
Code, corpus, prompts, raw run logs, and analysis scripts are available at \url{https://github.com/sharath568/verimig}. Release \texttt{v1.1-camera-ready} matches the results in this paper; earlier results were superseded by the corrections described in Section~VII.

\end{document}